\documentclass[lettersize,journal]{IEEEtran}
\usepackage{amsmath,amsfonts,amssymb,amsthm}
\usepackage{xcolor}
\usepackage[table, dvipsnames]{xcolor}
\usepackage{algorithm}
\usepackage{algpseudocode}
\usepackage{array}
\usepackage{textcomp}
\usepackage{stfloats}
\usepackage{url}
\usepackage{verbatim}
\usepackage{graphicx}
\usepackage{cite}
\usepackage{multirow}
\usepackage{caption}
\usepackage{subcaption}
\usepackage{hhline}

\usepackage{booktabs}
\usepackage{colortbl}
\usepackage{adjustbox}
\usepackage{enumitem}
\usepackage{makecell}

\def\BibTeX{{\rm B\kern-.05em{\sc i\kern-.025em b}\kern-.08em
    T\kern-.1667em\lower.7ex\hbox{E}\kern-.125emX}}
\usepackage{balance}

\def\b0{{\pmb{0}}} 

\begin{document}
	
\title{Resilience in 6G MIMO Beamforming Systems}

\author{Kwonyeol Park, Beomsoo Ko, Hyeongjun Park, Geonhee Lee, Byungseung Kim, and Junil Choi}



\maketitle

\begin{abstract}
The evolution toward sixth-generation (6G) wireless systems demands not only higher spectral efficiency and lower latency, but also the ability to sustain service under practical disturbances. In massive multiple-input multiple-output (mMIMO) systems, the increasing complexity of multi-antenna arrays introduces failure modes that performance optimization alone cannot address. This article positions resilience as a first-class design criterion for mMIMO beamforming systems, encompassing two complementary pillars: proactive beam management that mitigates beam misalignment before service degradation occurs, and self-healing that restores beam quality after partial antenna-element failures. Simulation results show that a conditional quantile-learning long short-term memory (CQL-LSTM) framework maintains higher 10th-percentile spectral efficiency across user equipment (UE) speeds up to 120 km/h, while self-healing beamforming recovers beam quality close to the aperture-limited level under partial antenna-element failures. We further discuss how both mechanisms align with the open radio access network (O-RAN) architecture.
\end{abstract}


\section{Introduction}\label{sec1}
The evolution of wireless communication systems is increasingly shaped by the demand for higher peak data rates, ultra-low latency, massive connectivity, and dependable service continuity \cite{kwonyeol2026UE}. In fifth-generation (5G) new radio (NR), these requirements have been addressed in part by deploying massive multiple-input multiple-output (mMIMO) technologies. In sixth-generation (6G) systems, mMIMO is expected to evolve further by leveraging new spectrum from upper-mid-band to sub-terahertz and incorporating multi-transmission/reception point operation \cite{Lin_2025_3GPPRel19Evolution}.

This performance-driven evolution, however, also exposes a fundamental vulnerability. As mMIMO systems scale to larger antenna arrays to generate pencil-thin beams and rely on highly adaptive tracking techniques, such beamforming operation becomes increasingly sensitive to disturbances that are difficult to avoid in practical deployments \cite{giordani2019standalone}. Among the disturbances, hardware degradation and channel-driven misalignment are particularly consequential, since conventional beam management relies on two implicit assumptions: a well-calibrated antenna array and timely channel state information (CSI). Specifically, a large-scale antenna array contains numerous radio-frequency (RF) chains, phase shifters, power amplifiers, and antenna elements, each of which may degrade over time, undermining the calibration assumption. In addition, a millimeter-wave (mmWave) or sub-terahertz beam can provide high array gain when perfectly aligned, yet even a small angular mismatch caused by user equipment (UE) mobility, sudden blockage, or CSI aging may lead to severe link quality degradation, undermining the freshness assumption.

These issues suggest that mMIMO systems should not be designed only for peak spectral efficiency (SE) under ideal conditions but should also be architected for resilience against channel dynamics and hardware impairments. Rather than replacing conventional performance metrics, resilience is a fundamental design paradigm that determines whether the promised performance of advanced mMIMO systems can be consistently sustained in practical networks \cite{megarry2025detection}.

In this article, we examine resilience through two complementary beamforming mechanisms. The first is proactive beam management, designed to mitigate time-varying channel degradation such as mobility-induced beam misalignment. Instead of relying on reactive procedures after link degradation occurs, proactive beam management predicts such degradation and adapts beam configurations in advance. Existing beam prediction and tracking studies have extensively explored this predictive direction~\cite{xue2024survey}. However, they primarily focus on predicting beam directions or link quality rather than targeting lower-tail link performance. To address this gap, we introduce a conditional quantile-learning long short-term memory (CQL-LSTM) framework that dynamically selects the beamwidth based on the temporal history of beam-quality observations. Through this framework, we examine how proactive beamwidth adaptation can improve not only average SE but also the 10th-percentile SE, which we refer to as P10-SE, capturing the reliability floor of the link.

The second mechanism is antenna self-healing, which addresses persistent hardware impairments such as antenna-element failures. Self-healing has traditionally been studied from a network-level failure-management perspective~\cite{tarrias2023failure}, while element-level array recovery constitutes a distinct physical-layer problem. 
As antenna arrays scale up, partial element failures become expected operational conditions that distort the radiation pattern and degrade link quality. Self-healing beamforming detects faulty elements and reoptimizes the beamforming weights over the remaining healthy aperture. Although this process cannot fully recover the peak gain of the original fault-free array due to the reduced effective aperture, it effectively restores the target beam quality and suppresses sidelobe leakage caused by the faulty elements.

These two mechanisms operate over distinct disturbance domains and timescales. Proactive beam management targets temporal uncertainty in the wireless channel, whereas antenna self-healing compensates for spatial uncertainty in the array aperture. They therefore illustrate two distinct but complementary routes toward resilience in 6G mMIMO beamforming systems. Both mechanisms align with ongoing 3rd generation partnership project (3GPP) and open radio access network (O-RAN) standardization efforts, where artificial intelligence and machine learning (AI/ML)-assisted beam management, hardware anomaly detection, and RAN intelligence are recognized as key enablers toward 5G-Advanced and beyond \cite{3gpp.38.843}. The main contributions of this article are summarized as follows.
\begin{itemize}
    \item \textbf{Resilience-aware beamforming:} We frame resilience in 6G mMIMO beamforming through adaptability and recoverability, while distinguishing it from robustness and reliability.

\item \textbf{Proactive beam management under mobility:} We develop a CQL-LSTM framework that predicts target-quantile SE and proactively adapts beamwidth under mobility, with ablations isolating the gains from adaptation, temporal prediction, and quantile learning.

 \item \textbf{Self-healing beamforming under antenna-element failures:}
    We examine antenna self-healing as a recoverability case study and quantify target-gain, radiation-pattern, and sidelobe recovery under partial element failures.

    \item \textbf{O-RAN-enabled resilience architecture:}
    We map both mechanisms to the O-RAN hierarchy and clarify their operation across open distributed unit (O-DU), near-real-time RAN intelligent controller (near-RT RIC), non-RT RIC, and service management and orchestration (SMO).
    
\end{itemize}
Collectively, these contributions shift beamforming design from performance optimization toward resilience under mobility, CSI aging, and hardware degradation.

\section{Defining Resilience in 6G MIMO Beamforming}\label{sec2}
This section establishes the conceptual foundation of resilience for mMIMO beamforming systems. We first identify the operational fragility of conventional beam management, then define resilience as a complementary design criterion, and finally map resilience functions to the O-RAN architecture.

\subsection{Operational Fragility in Beamforming Systems}\label{sec2.A}
Beamforming has become a pivotal technique for enhancing the capacity of 5G NR systems by coherently combining signals across a large-scale antenna array to form high-gain directional beams and support multi-user MIMO multiplexing. 
In current 5G NR systems, beam management is governed by well-established 3GPP procedures, including channel state information reference signal (CSI-RS)-based measurement, CSI reporting, codebook-based precoding, and beam failure recovery (BFR) \cite{3gpp.38.213}. These beam management functions establish the closed-loop control required to maintain link quality under time-varying channel conditions.

However, this beam management loop is built on the two implicit assumptions introduced in Section~\ref{sec1}: a well-calibrated antenna array and timely CSI. Both assumptions are reasonable under nominal operating conditions, yet each becomes increasingly fragile as mMIMO systems scale. In large-scale antenna arrays, even a small fraction of faulty antenna elements can distort the effective aperture and alter the radiation pattern. Under UE mobility or abrupt blockage, the beam management loop also suffers from CSI aging.

Conventional 5G NR beam management is inherently reactive. The UE monitors link quality using synchronization signal blocks (SSBs) or CSI-RSs, evaluates layer-1 reference signal received power (L1-RSRP), and reports beam-related measurements for beam refinement or BFR \cite{3gpp.38.213}. Since these measurement-and-report procedures are triggered only after link quality has already degraded, reactive control loops cannot fully eliminate packet dropouts, hybrid automatic repeat request (HARQ) retransmission stalls, or service interruptions during the recovery latency window.

\begin{figure}[t]
    \centering
    \includegraphics[width=1\columnwidth]{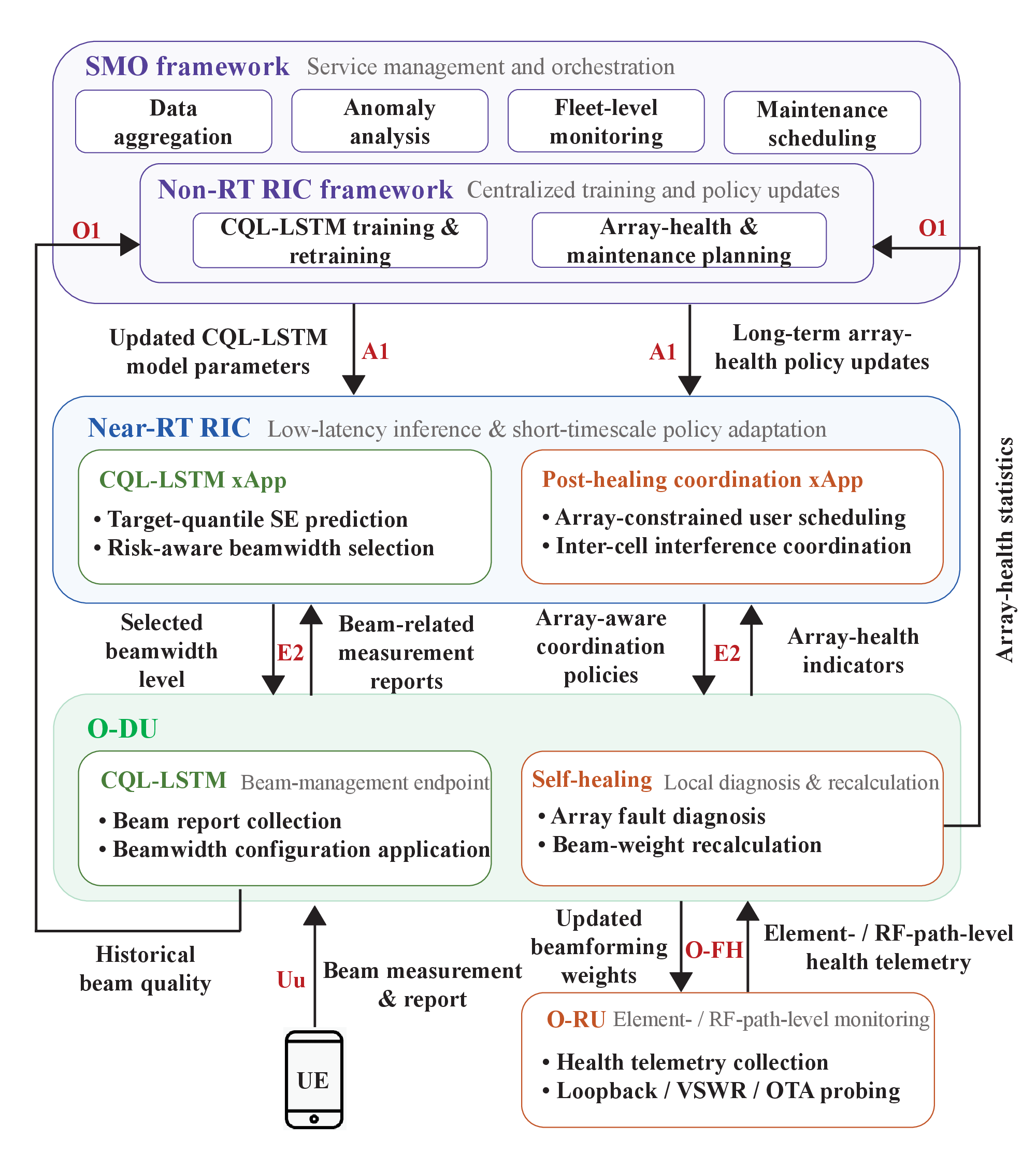}
    \caption{Proposed O-RAN-enabled resilience architecture for mMIMO beamforming.}
    \label{fig:oran_final}
\end{figure}

\subsection{Resilience as a Complementary Design Paradigm}
\label{sec2.B}
Conventional performance evaluation focuses on average SE, peak throughput, latency, or energy efficiency. Although these metrics are indispensable for system design, they do not fully characterize beamforming systems under practical disturbances. Resilience, therefore, provides a complementary view. In this article, resilience refers to the capability of mMIMO beamforming systems to adapt before severe degradation and recover afterward. This definition distinguishes resilience from robustness, which refers to maintaining acceptable performance under bounded stress without immediate reconfiguration, and from reliability, which characterizes the ability to satisfy a required service level.

Accordingly, this resilience definition emphasizes two properties. Adaptability denotes the capability to adjust the system configuration as the radio environment or hardware condition changes, encompassing dynamic serving-beam switching, beamwidth adaptation, and precoding weight updates after fault detection. Recoverability describes how effectively the mMIMO beamforming system restores target performance after link degradation. Robustness remains the first line of defense, while active adaptation or recovery becomes necessary once its operating margin is exceeded. This article therefore addresses adaptability through proactive beamwidth adaptation and recoverability through self-healing after antenna-element failures. Although the two mechanisms are not explicitly coordinated, beamwidth adaptation operates on the effective array state resulting from self-healing.

Together, these mechanisms illustrate complementary aspects of resilience in mMIMO beamforming. Since resilience spans multiple dimensions of system behavior, this article focuses on metrics tailored to each disturbance. P10-SE characterizes lower-tail performance under mobility, while residual target-gain loss and radiation-pattern restoration assess recovery effectiveness after partial antenna-element failures.

\begin{figure}[t]
    \centering
    \includegraphics[width=\columnwidth]{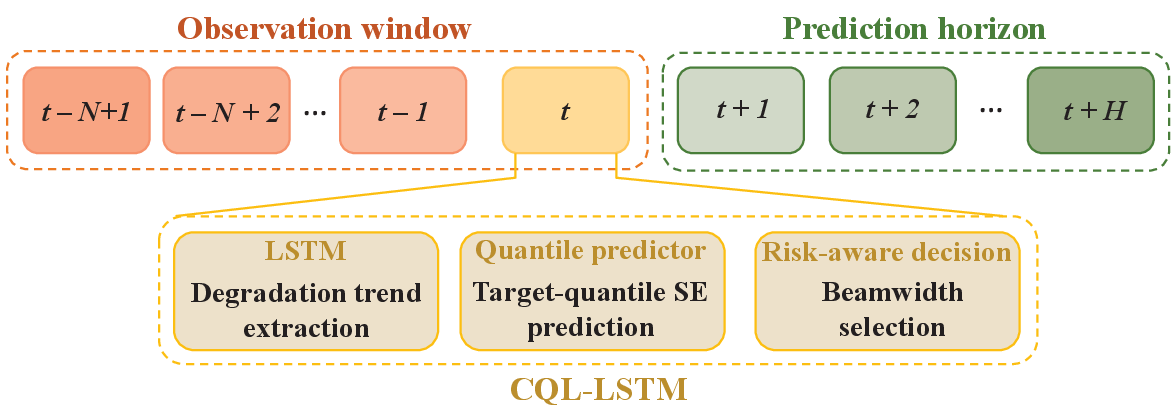}
    \caption{Overall structure of the CQL-LSTM framework along the decision timeline.}
    \label{fig:CQL_LSTM}
\end{figure}

\subsection{O-RAN-based Architecture for Resilience}
\label{sec2.C}

Resilience is not merely a link-level property. It demands a RAN-side control architecture capable of closed-loop observation, decision, and actuation across multiple timescales. Proactive beam management requires low-latency local inference and rapid configuration updates, whereas self-healing calls for element-level monitoring, failure diagnosis, and weight reoptimization. In addition, long-term maintenance aggregates array-health statistics across deployed radio units.

This functional separation naturally maps to the layered control hierarchy of the O-RAN architecture, as shown in Fig.~\ref{fig:oran_final}. The near-RT RIC can support AI/ML-assisted beam management and short-timescale policy adaptation, while the non-RT RIC, operating within the SMO framework, can support centralized model training and longer-timescale policy updates. The SMO framework additionally provides fleet-level monitoring, anomaly analysis, and maintenance scheduling. Sections~\ref{sec3} and~\ref{sec.4} detail how proactive beam management and antenna self-healing, respectively, are realized within this control hierarchy.





\section{Proactive Beam Management: Sustaining Lower-Tail Performance Under Mobility}
\label{sec3}

A natural response to the demand for higher SE is to scale up the antenna array. However, array scaling raises the average-performance ceiling without necessarily protecting the lower-tail reliability floor under mobility, motivating beam management that proactively adapts the beam configuration before mobility-induced misalignment causes severe degradation. This section presents the proposed CQL-LSTM framework for proactive beamwidth adaptation, examines its performance under a range of UE speeds and array sizes, and discusses how the framework aligns with O-RAN and 3GPP standardization efforts.

\subsection{CQL-LSTM for Proactive Beamwidth Adaptation}
\label{sec3.a}
The proposed approach integrates conditional quantile-learning with a long short-term memory network to dynamically adapt the beamwidth before severe link degradation occurs. The CQL-LSTM framework estimates the future target-quantile SE, i.e., the SE at the prescribed quantile, of each candidate beamwidth level from historical observations \cite{rodrigues2020beyond}. Unlike mean-based link-quality prediction, this approach directly focuses on severe SE drops that may occur under mobility-induced beam misalignment. The framework is trained offline on labeled channel trajectories and applied online at every decision slot. The overall structure of the CQL-LSTM framework, from the observation window to the beamwidth decision, is illustrated in Fig.~\ref{fig:CQL_LSTM}.

At each decision slot, the CQL-LSTM framework shifts the observation window to the most recent $N$ slots and updates the prediction accordingly. This sequence includes the temporal evolution of the narrow reference-beam quality, periodically probed measurements of wider beamwidth levels, and the age of the most recent probing information. The LSTM component extracts temporal patterns from this sequence, such as a sustained degradation trend in the reference-beam quality. These patterns help identify whether the UE is moving toward the edge of the serving beam coverage, even when the instantaneous SE has not yet dropped below the quality-of-service (QoS) threshold.

The conditional quantile predictor then estimates the near-future target-quantile SE over a prediction horizon of $H$ slots for each beamwidth configuration, including narrow, medium, and wide beams. The beamwidth decision follows a risk-aware rule: when at least one beamwidth level is predicted to satisfy the QoS threshold on target-quantile SE, the narrowest reliable candidate is selected to preserve beamforming gain. Otherwise, the CQL-LSTM framework selects the beamwidth with the largest predicted target-quantile SE to reduce the severity of potential degradation.

\begin{figure}[t]
    \centering
    \begin{subfigure}{\linewidth}
        \centering
        \includegraphics[width=.9\textwidth]{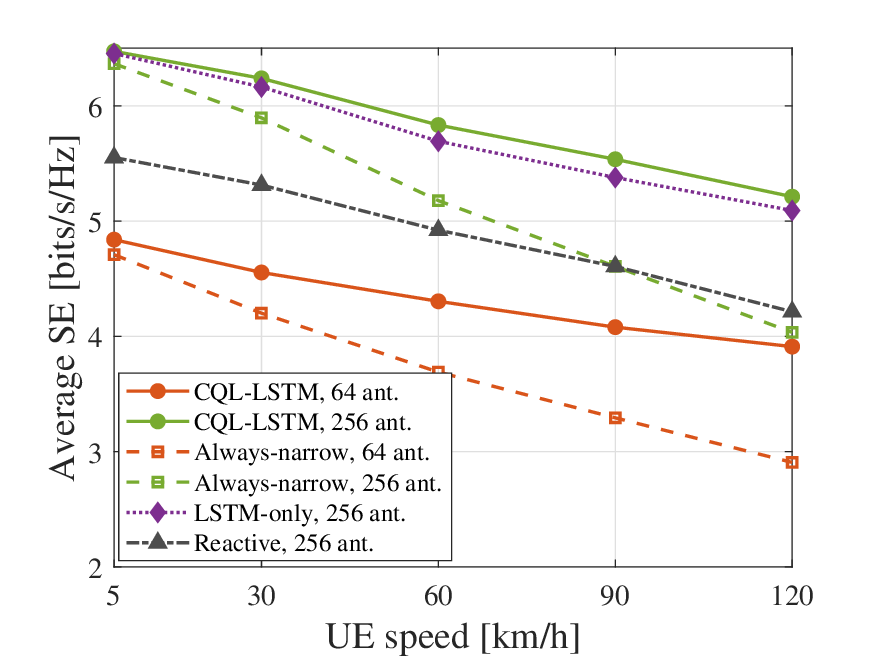}
        \caption{Average SE versus UE speed.}
        \label{fig:avg_se}
    \end{subfigure}
    \vspace{0.5em}
    \begin{subfigure}{\linewidth}
        \centering
        \includegraphics[width=.9\textwidth]{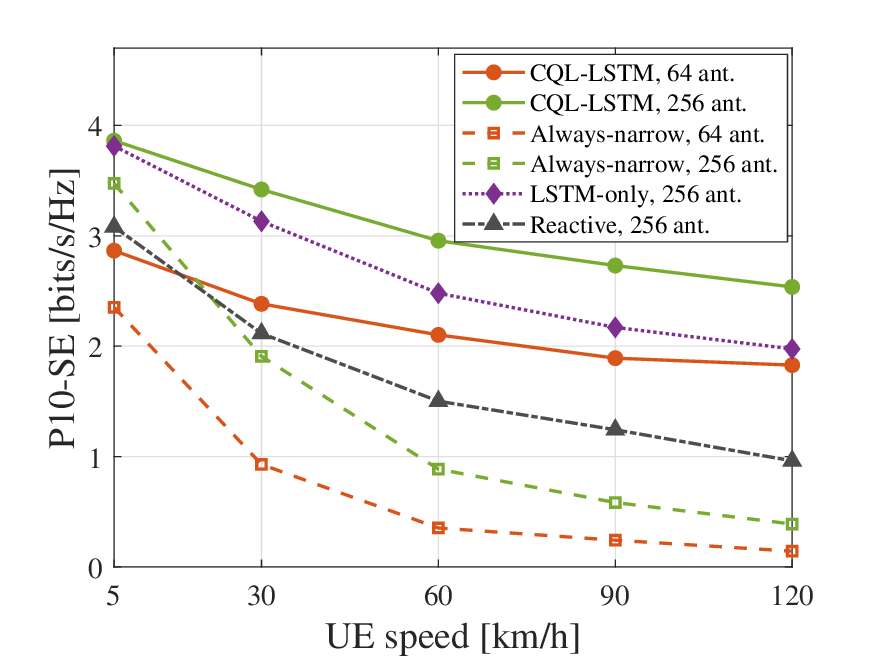}
        \caption{P10-SE versus UE speed.}
        \label{fig:p10_se}
    \end{subfigure}
    \caption{Average and P10-SE for arrays with 64 and 256 antenna elements, using  a target QoS threshold of 2.5 bit/s/Hz, $N=100$, and $H=10$ slots.}
    \label{fig:beam_performance}
\end{figure}

\subsection{Mobility-Aware Evaluation: Average SE versus P10-SE}

To evaluate the CQL-LSTM framework, we consider uniform planar arrays (UPAs) with 64 and 256 antenna elements under a 3GPP Urban Micro (UMi) street-canyon channel environment implemented in NVIDIA Sionna \cite{hoydis2023sionna}. The UE speed ranges from 5 to 120 km/h. The beam codebook includes three discrete Fourier transform (DFT)-based beamwidth levels: the narrow beam employs a single central direction, while the medium and wide beams combine an increasing number of adjacent directions around this central beam. For benchmarking, we consider three baselines. The always-narrow policy fixes the beamwidth to the narrowest level, the reactive scheme adapts the beamwidth using only the current link condition without prediction, and the LSTM-only predictor estimates the future mean SE without quantile-oriented learning.

Fig.~\ref{fig:avg_se} shows that, for both the CQL-LSTM framework and the always-narrow policy, expanding the array from 64 to 256 elements consistently raises the average SE across the mobility range, confirming the benefit of physical aperture scaling. However, Fig.~\ref{fig:p10_se} reveals that this performance gain does not automatically protect the reliability floor. The always-narrow policy suffers a sharp P10-SE decrease as UE speed increases even with 256 elements, 
since serving-beam switching occurs only after link quality has already deteriorated significantly.

Focusing on the 256-element array, the CQL-LSTM framework achieves the highest P10-SE across UE speeds, reaching approximately 2.54~$\mathrm{bits/s/Hz}$ at 120~$\mathrm{km/h}$. The always-narrow policy degrades most severely, down to 0.39~$\mathrm{bits/s/Hz}$ at 120~$\mathrm{km/h}$. The reactive scheme mitigates this degradation by widening the beam only after the SE drops below the threshold, yet its delayed response still results in a P10-SE of only 0.96~$\mathrm{bits/s/Hz}$. The LSTM-only predictor, built on the same encoder as the CQL-LSTM framework, tracks the mean rather than the target-quantile SE, trailing CQL-LSTM by about 0.56~$\mathrm{bits/s/Hz}$. These results demonstrate the additional benefit of proactive, quantile-aware beamwidth adaptation in protecting lower-tail performance under mobility, supporting the adaptability aspect of resilience.

\subsection{Standardization Pathway for Proactive Beam Management}
The CQL-LSTM framework maps naturally to the O-RAN control hierarchy illustrated in Fig.~\ref{fig:oran_final}. Within the near-RT layer, the beamwidth adaptation logic can be deployed as an xApp that receives updated beam-related measurements from the O-DU through the E2 interface, including the current beam quality and the probed quality of other beamwidth candidates with their probing ages, consistent with the observation structure in Section~\ref{sec3.a}. At each decision instant, the xApp updates the observation window, performs rolling-horizon CQL-LSTM inference, and returns the selected beamwidth level to the O-DU. At a slower timescale, model training and retraining can be offloaded to the non-RT RIC within the SMO framework, which collects historical beam-quality observations through the O1 interface to update the CQL-LSTM model and distributes the updated parameters to the near-RT RIC through the A1 interface. This separation keeps online beamwidth decisions within the near-RT control loop while offloading computationally heavier model updates to the non-RT timescale.

This architecture is also consistent with the 3GPP 5G-Advanced evolution. AI/ML-assisted beam management and CSI feedback enhancement have been identified as key study items under 3GPP Release 18 and Release 19, where data collection, model training, and inference-based beam prediction are being standardized as part of the NR air-interface evolution toward 6G \cite{lin2023embracing}. 

\section{Antenna Self-Healing Under Element Failures}
\label{sec.4}

Unlike beam misalignment that unfolds over milliseconds, antenna-element failure introduces a hardware impairment that persists until explicitly diagnosed and corrected. Faulty elements do not simply reduce the effective aperture of the array. They inject anomalous amplitude and phase responses into the radiated field, which degrade target-direction gain and distort the radiation pattern. As antenna arrays scale toward large-scale configurations in 6G, automated recovery from partial element failures becomes increasingly important for maintaining service continuity. In this section, we present a self-healing beamforming procedure based on faulty element detection and weight recalculation, evaluate recovery performance, and discuss O-RAN integration.

\subsection{Self-Healing through Beamforming Weight Reoptimization}
\label{sec4.a}

The proposed antenna self-healing procedure aims to restore beam quality after partial element failures without requiring immediate physical intervention. The core framework consists of three stages. In the first stage, element-level or RF-path-level monitoring identifies abnormal elements and characterizes their amplitude and phase deviations. Concretely, this detection relies on a combination of three mechanisms. First, loopback pilot measurements inject a known pilot signal through each RF chain and compare the received amplitude and phase against calibrated reference values. Second, voltage standing wave ratio (VSWR) monitoring detects impedance anomalies indicative of degraded antenna elements \cite{zhang20245g}. Third, periodic over-the-air (OTA) self-calibration probes cross-check the expected array response against observed far-field patterns \cite{zhang2024multiprobe}. Elements exhibiting amplitude deviations beyond a configured threshold or phase errors that cannot be compensated by existing calibration are flagged as faulty.

In the second stage, the beamforming weights are recalculated over the remaining healthy aperture to recover the target-direction gain while suppressing excess sidelobe leakage caused by faulty elements. The key idea is that self-healing targets the restoration of the overall radiation-pattern shape rather than merely maximizing peak gain. An uncompensated array with failed elements can produce irregular sidelobes that increase interference toward co-channel UEs. This type of spatial distortion cannot be captured by target-gain metrics alone. Several weight recalculation strategies are applicable in practice. A lookup table (LUT)-based approach precomputes compensated weight vectors for anticipated failure patterns offline and retrieves the appropriate weights upon fault detection. A simple masking approach sets the weights of faulty elements to zero and optionally applies amplitude tapering to adjacent healthy elements to suppress sidelobe distortion. A centralized approach offloads weight recalculation to a network-level controller, enabling coordinated recovery decisions across deployed radio units. In the third stage, the updated weights are applied to the array so that transmission can continue with a reconfigured radiation pattern.


\begin{figure}[t]
    \centering
    \includegraphics[width=0.98\columnwidth]{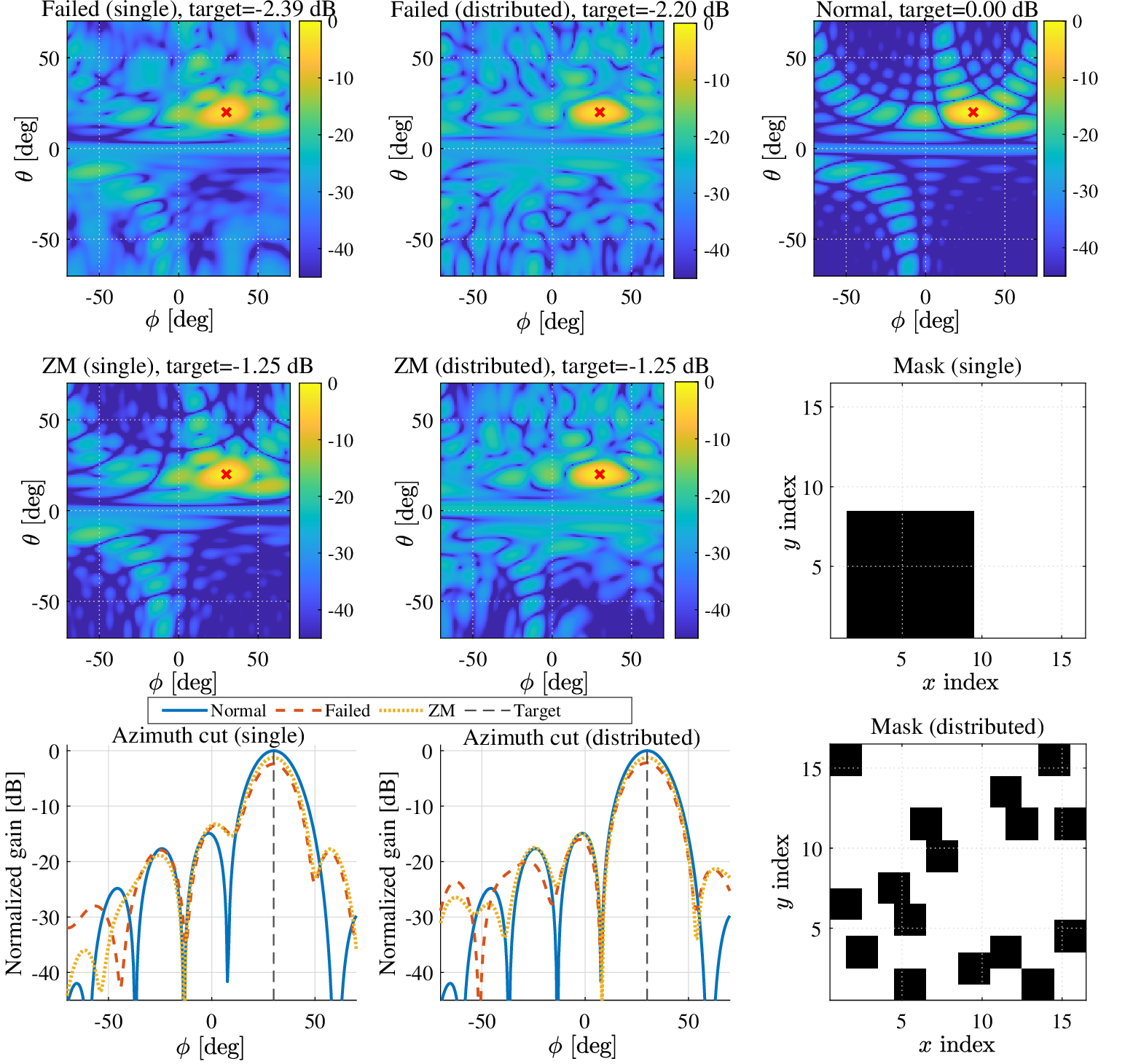}
    \caption{Self-healing beamforming under different failure patterns with 64 failed and 192 active elements.}
    \label{fig:self_healing}
\end{figure}

\subsection{Failure-Aware Evaluation: Target-Gain and Recovery}

The self-healing evaluation considers a 16-by-16 UPA with 256 antenna elements, of which 64 elements are degraded to represent a 25~$\%$ failure rate. The faulty elements are modeled with amplitude distortion and random phase errors to represent partially degraded transceiver chains. The faulty elements are assumed to be perfectly identified, consistent with high-accuracy fault diagnosis \cite{bi2025resilience}. For weight recalculation, the zero-masking (ZM) approach is adopted, in which the weights of faulty elements are set to zero regardless of their actual degradation level. This approach offers a simple baseline that discards the residual contribution of partially degraded elements rather than compensating for their distorted responses. All target-gain results are normalized to the peak gain of the healthy full array and expressed in decibels ($\mathrm{dB}$).

Two failure topologies are considered to capture different spatial structures of hardware degradation. The first is a single-cluster failure, where one contiguous eight-by-eight block of elements is corrupted. This topology represents localized damage, thermal stress, or a shared RF-path fault. The second is a distributed-cluster failure, where 16 smaller two-by-two clusters are spread across the array, reflecting spatially distributed degradation caused by aging, manufacturing variation, or multiple RF-chain impairments.

\begin{table}[t]
\centering
\caption{Target gain, peak sidelobe level (PSLL), and average sidelobe leakage under ZM- and PSO-based recovery}
\label{tab:pso_comparison}
\resizebox{\columnwidth}{!}{%
\begin{tabular}{c|cc|cc|cc}
\hline
\multirow{2}{*}{Metric (dB)} & \multicolumn{2}{c|}{6.25\%} & \multicolumn{2}{c|}{12.5\%} & \multicolumn{2}{c}{25.0\%} \\
\cline{2-7}
 & ZM & PSO & ZM & PSO & ZM & PSO \\
\hline
Target gain & $-0.28$ & $-1.14$ & $-0.58$ & $-1.21$ & $-1.25$ & $-1.66$ \\
PSLL        & $-14.95$ & $-15.95$ & $-14.99$ & $-15.74$ & $-15.09$ & $-15.93$ \\
Avg. leakage     & $-28.51$ & $-26.50$ & $-27.78$ & $-26.40$ & $-26.27$ & $-25.56$ \\
\hline
\end{tabular}%
}
\\[4pt]
\end{table}

Fig.~\ref{fig:self_healing} shows both failure cases. The target-direction gain drops to approximately -2.39~$\mathrm{dB}$ for the single-cluster failure and -2.20~$\mathrm{dB}$ for the distributed-cluster failure, with both failed patterns exhibiting main-beam degradation and elevated irregular sidelobes. After adopting ZM, the target-direction gain recovers to approximately -1.25~$\mathrm{dB}$ in both cases, corresponding to the aperture-limited level with 192 healthy elements remaining, and the azimuth cuts confirm that the main-beam shape is partially recovered. 

To further evaluate the self-healing strategy, Table~\ref{tab:pso_comparison} compares ZM with an amplitude-only particle swarm optimization (PSO)-based recovery adapted from~\cite{munsif2024malfunctioning}, under randomly distributed failures at 6.25~\%, 12.5~\%, and 25~\%. Across all three ratios, ZM retains a higher target-direction gain and a lower average sidelobe leakage, whereas PSO reduces the peak sidelobe level by 0.8--1.0~$\mathrm{dB}$ at the cost of additional gain loss and increased leakage. These results reflect a tradeoff between gain-efficient recovery and sidelobe-oriented pattern shaping.

These results yield three key lessons. First, target-gain loss caused by antenna-element failures is not only a matter of reduced transmit power. Corrupted elements can distort the radiation pattern and increase sidelobe leakage that affects neighboring links. Second, self-healing can recover beam quality approaching the aperture-limited level imposed by the remaining healthy aperture, supporting the recoverability aspect of resilience under partial array degradation. Third, recovery from antenna-element failures involves a tradeoff between target gain preservation and  peak sidelobe suppression, depending on the recovery objective.

\subsection{Standardization Pathway for Antenna Self-Healing}
Antenna self-healing in an O-RAN-enabled framework can begin with element- or RF-path-level health telemetry, obtained from the loopback, VSWR, and OTA diagnostics introduced in Section~\ref{sec4.a}. This telemetry is collected at the open radio unit (O-RU) and delivered to the O-DU through the open fronthaul (O-FH) interface. Based on this telemetry, the O-DU identifies the faulty elements, recalculates the beamforming weights over the remaining healthy aperture, and applies the updated weights at the O-RU, sustaining the active links to served UEs.

Following the local recovery, the reconfigured array state is reported to higher-layer radio resource management through the E2 interface. Specifically, the O-DU reports abstracted array-health indicators to the near-RT RIC, which can return array-aware coordination policies to the O-DU for multi-user scheduling and inter-cell interference management under the reconfigured array constraints. Beyond this fast recovery loop, the non-RT RIC and other SMO functions aggregate array-health statistics across deployed RUs, enabling fleet-level anomaly detection and predictive maintenance planning to proactively identify degrading elements before local degradations accumulate into network-wide QoS issues.

\section{Open Issues and Future Directions}
\label{sec5}
Resilience in mMIMO beamforming systems cannot be achieved by a single algorithm or a single network function. The mechanisms presented in this article illustrate that dependable service continuity requires coordinated control across channel dynamics, array-health conditions, control timescales, and RAN layers. This section synthesizes the design principles that emerge from this perspective and identifies the open challenges that must be addressed before resilience-aware beamforming can be realized in operational 6G networks.

\subsection{Non-Stationarity in AI/ML-Assisted Beam Management}
As discussed in Section~\ref{sec.4}, antenna-element failures alter the effective aperture of the array, causing the same beam index or beamwidth level to no longer produce the radiation pattern that beam management originally intended. While self-healing restores the target-direction gain, the resulting radiation pattern still differs from the nominal, fault-free array response for which the beam management policy was designed.

This mismatch creates a non-stationarity problem for AI/ML-assisted beam management. A predictor trained under a healthy array learns the mapping from beam-quality observations to future link quality based on the nominal radiation pattern. After self-healing, however, the same observation history may correspond to a different future SE under the reconfigured array, since the underlying mapping itself has changed. Yet without retraining, the predictor continues to operate as if the array were unchanged, even though its core assumption no longer holds. This challenge is closely related to AI/ML model lifecycle management, which has been studied within 3GPP 5G-Advanced for use cases such as beam management, CSI feedback enhancement, and positioning. Existing discussions mainly emphasize data collection, model training, inference, and performance evaluation under environment- or channel-dependent variations \cite{3gpp.38.843}. Extending this lifecycle perspective to hardware-induced non-stationarity, where distribution shifts are triggered by physical array degradation rather than only by environmental change, remains an important open issue for resilience-aware beamforming.

\subsection{Resilience in Emerging 6G Architectures}

The beamforming mechanisms considered in this article assume a co-located, centralized mMIMO array. However, 6G is expected to evolve toward more heterogeneous and distributed architectures, in which the underlying assumption of a single, co-located array no longer applies, and a distinct set of resilience challenges emerges.

In cell-free mMIMO, hardware degradation at one access point can affect cooperative beamforming across multiple access points, making resilience a distributed coordination problem rather than a purely local recovery task. Reconfigurable intelligent surfaces (RIS) introduce additional complexity, as RIS element failures may reshape the effective propagation environment in ways that are difficult to distinguish from natural channel variation, blurring the boundary between hardware degradation and environmental change. For integrated sensing and communication (ISAC) systems, the resilience problem becomes multi-objective since sensing and communication functions share the same array hardware. An element failure can degrade both functions simultaneously, yet not necessarily by the same amount. Self-healing must therefore be jointly evaluated against sensing-oriented metrics, e.g., Cramér--Rao bound (CRB) for sensing accuracy, and communication-oriented metrics, e.g., achievable SE and P10-SE, rather than treated as a single-objective recovery task. 
Lastly, non-terrestrial networks (NTNs), including low-earth-orbit (LEO) satellite systems and high-altitude platform stations, further amplify the need for autonomous resilience. Rapid platform motion, Doppler variation, and limited physical accessibility make autonomous self-healing and remote health monitoring particularly important. Given these operational constraints, proactive beam management that anticipates degradation before severe link impairment occurs may become more critical than reactive self-healing alone. 

\subsection{Cross-Layer Resilience Coordination}
Although the resilience mechanisms presented in this article operate primarily at the physical layer, the consequences of beamwidth adaptation and beamforming weight reoptimization propagate upward through the RAN protocol stack, creating cross-layer interactions that cannot be resolved at the physical layer alone.

When self-healing reduces the effective aperture, the medium access control (MAC) scheduler may continue assigning co-channel users to spatial streams that the degraded array can no longer adequately separate, leading to elevated intra-cell interference even when target-direction gain has been successfully restored. Similarly, proactive beamwidth adaptation changes the interference footprint of the serving cell, affecting inter-cell coordination decisions at higher layers. Resolving these inconsistencies requires that array-health state and beam reconfiguration events be communicated upward through the protocol stack in a timely and actionable form. Within the O-RAN architecture, this coordination maps naturally to the near-RT RIC, which has visibility over both physical-layer beam-quality indicators and MAC-layer scheduling state. However, current O-RAN specifications do not define how array-health and beam reconfiguration events should jointly trigger coordinated updates across these layers, and establishing the necessary signaling primitives and policy frameworks represents an important open direction for future 6G standardization.

\section{Conclusions}
\label{sec6}

6G MIMO beamforming systems should be designed not only to maximize peak performance, but also to sustain service continuity under practical disturbances. This article positions resilience as a first-class design criterion, realized through proactive beam management and antenna self-healing, which operate as complementary mechanisms across distinct disturbance domains and timescales. Embedding these functions into an O-RAN-enabled architecture provides a practical path toward closed-loop resilience across control timescales.
At the same time, several open issues remain, including the non-stationarity that self-healing introduces into AI/ML-assisted beam management, the extension of resilience principles to cell-free, RIS-aided, ISAC, and non-terrestrial architectures, and the cross-layer signaling needed to coordinate physical-layer reconfiguration with higher-layer RAN control. Addressing these challenges will be essential for turning high theoretical performance into dependable service in real 6G networks.

\section*{Acknowledgment}
This work was supported in part by Samsung Electronics Co., (IO251210-14274-01); and in part by Institute of Information \& communications Technology Planning \& Evaluation (IITP) under 6G·Cloud Research and Education Open Hub (IITP-2026-RS-2024-00428780) grant funded by the Korea government (MSIT). 


\bibliographystyle{IEEEtran}
\bibliography{refs_all}

\section*{Biographies}
\vspace{-3em}
\begin{IEEEbiographynophoto}{Kwonyeol Park} (kwon10.park@kaist.ac.kr) received his M.S. degree in Electrical Engineering from Korea University in 2014. He is currently pursuing the Ph.D. degree with the School of Electrical Engineering from KAIST. Since 2015, he has been with the S.LSI division, Samsung Electronics, as a Senior Engineer.
\end{IEEEbiographynophoto}
\vspace{-2em}
\begin{IEEEbiographynophoto}{Beomsoo Ko} (kobs0318@kaist.ac.kr) received his M.S. and Ph.D. degrees from the School of Electrical Engineering from KAIST in 2023 and 2026, respectively.
\end{IEEEbiographynophoto}
\vspace{-2em}
\begin{IEEEbiographynophoto}{Hyeongjun Park} (mika0303@kaist.ac.kr) received his M.S. degree from the School of Electrical Engineering from KAIST in 2025, where he is currently pursuing the Ph.D. degree.
\end{IEEEbiographynophoto}
\vspace{-2em}
\begin{IEEEbiographynophoto}{Geonhee Lee} (peppermint01@kaist.ac.kr) received his B.S. degree from the School of Electrical Engineering from KAIST in 2025, where he is currently pursuing the M.S. degree.
\end{IEEEbiographynophoto}
\vspace{-2em}
\begin{IEEEbiographynophoto}{Byungseung Kim} (bseung.kim@samsung.com) received his Ph.D. degree in Electrical Engineering from Seoul National University in 2009. Since 2009, he has been with the S.LSI division, Samsung Electronics, where he is currently the Vice President.
\end{IEEEbiographynophoto}
\vspace{-2em}
\begin{IEEEbiographynophoto}{Junil Choi}
(junil@kaist.ac.kr) received his Ph.D. degree in Electrical and Computer Engineering from Purdue University in 2015. He is now with the School of Electrical Engineering at KAIST as an associate professor.
\end{IEEEbiographynophoto}

\vfill
	
\end{document}